\documentclass[british,a4paper,11pt]{article}
\usepackage[T1]{fontenc}
\usepackage[latin9]{inputenc}
\usepackage{parskip}
\usepackage{color}
\usepackage{verbatim}
\usepackage{url}
\usepackage{varwidth}
\usepackage{amstext}
\usepackage{amssymb}
\usepackage{graphicx}

\makeatletter

\newcommand{\lyxmathsym}[1]{\ifmmode\begingroup\def\b@ld{bold}
  \text{\ifx\math@version\b@ld\bfseries\fi#1}\endgroup\else#1\fi}

\providecommand{\tabularnewline}{\\}
\newenvironment{cellvarwidth}[1][t]
    {\begin{varwidth}[#1]{\linewidth}}
    {\@finalstrut\@arstrutbox\end{varwidth}}

\usepackage{lineno}
\usepackage{jinstpub}

\makeatother

\usepackage{babel}
\begin{document}
\title{\begin{center}Characterising Multi-Grid T-REX Prototypes with the EMMA Thermal Neutron Beam \end{center}}
\author[a]{A. Bakis}
\author[a]{M. Aouane}
\author[a]{D. Pfeiffer}
\author[b,1]{J.R.M. Annand \note{Corresponding author.}}
\author[a]{F. Piscitelli}
\author[a]{R. Andersson}
\author[a]{K. Fissum}
\author[b]{K. Livingston}
\author[c]{G. Mauri}
\author[c]{D. Raspino}
\affiliation[a]{Detector Group, European Spallation Source ERIC, SE-221 00 Lund, Sweden}
\affiliation[b]{School of Physics and Astronomy, University of Glasgow G12 8QQ, Scotland, UK}
\affiliation[c]{ISIS Facility, Rutherford Appleton Laboratory, Harwell Campus, Oxfordshire OX11 0QX, UK}
\emailAdd{john.annand@glasgow.ac.uk}
\abstract{The thermal neutron response of two prototype Multi-Grid detectors, TRP-1 and TRP-3, has been measured at the EMMA test beam line of the ISIS neutron spallation source. This tested the ability of internal grid shielding to reduce the sensitivity of the detector to neutrons which scatter from material in and around the Multi-Grid before detection. Multiple scattering produces tails on the time-of-flight distributions, which can mask contributions from relatively weak inelastic processes. The detectors employed nominally identical configurations of the normal blades of the grids. However TRP-1 used radio-purity Al for the radial blades, while TRP-3 had Ni-plated Al/ radial blades, which provide the internal neutron shielding. Measurements have been made with the detectors placed directly in the neutron beam and also for neutron scattering from a vanadium sample, with the detectors located below the sample. The data are compared with a Geant-4 based model of the experiment.}
\maketitle
\flushbottom


\section{\protect\label{sec:Introduction}Introduction}

This work describes a comparison of the response of two prototype
Multi-Grid (MG) detectors, measured at the EMMA thermal neutron beam
line \cite{EMMA} of the ISIS neutron spallation source in the UK.
It follows on from previous measurements at ISIS to characterise neutron
interactions in the structural materials of MG detectors \cite{MG-materials}
and to test the electronic readout system \cite{MG_VMM}.

\begin{figure}[h]
\includegraphics[width=1\columnwidth]{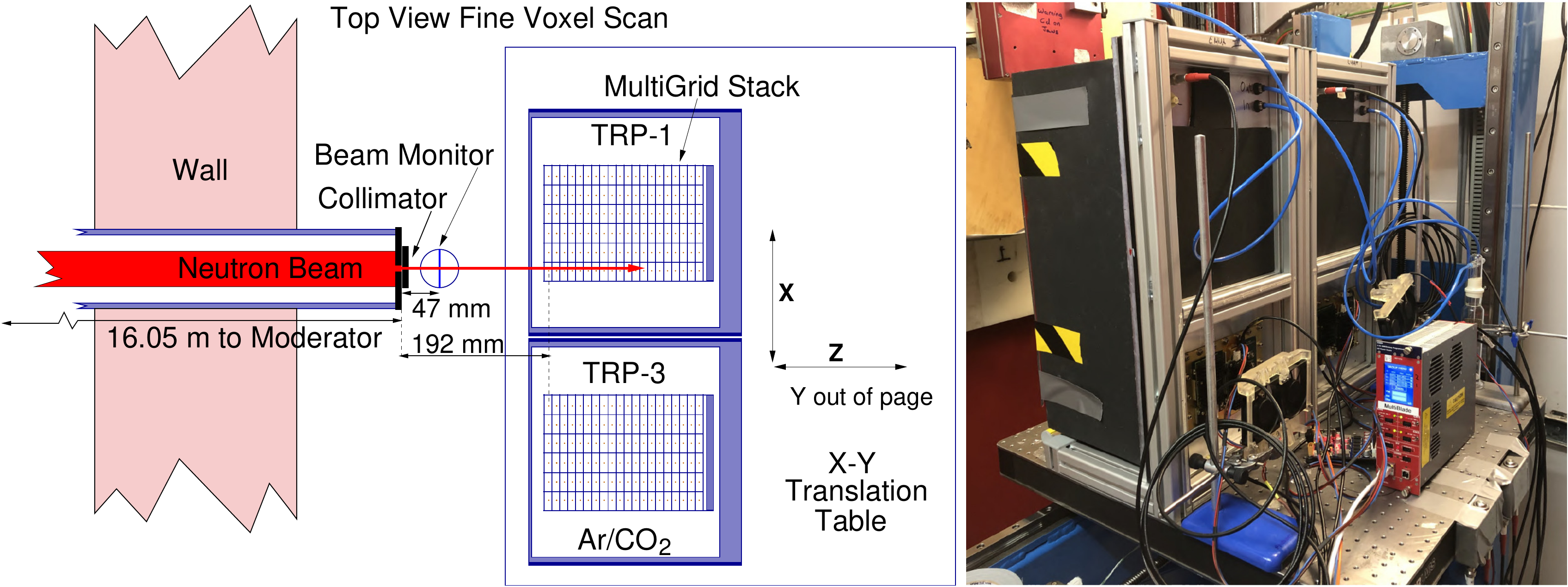}

\caption{\protect\label{fig:TRP1/3-direct-beam}The setup for measurements
with direct beam. Left: schematic of the top view of the layout showing
the position of the MG with respect to the neutron beam. The normal
blades of the grids in the MG stack $ $are aligned perpendicular
to the neutron beam, while the radial blades are parallel to the neutron
beam. Right: photograph of the detectors sitting on the X-Y table,
which was lowered for installation.}
\end{figure}

MG technology for detection of thermal or cold neutrons, originally
developed at ILL \cite{ILL}, will be used for the T-REX bi-spectral
chopper spectrometer, under installation at the European Spallation
Source (ESS) \cite{ESS}. MG is a vertical stack of grids, each a
rectangular lattice of normal and radial Al blades (Fig.~\ref{fig:TRP1/3-direct-beam}).
The grids form the cathodes of a voxelised, boron-lined proportional
counter (VBPC), with wires strung vertically through the centres of
each voxel providing the anodes. The normal blades are coated at ESS
with $\mathrm{^{10}B}$-enriched $\mathrm{B_{4}C}$ \cite{B4Cfilm},
and neutron capture in this film of $\mathrm{B_{4}C}$ produces $\mathrm{^{4}He}$
and $\mathrm{^{7}Li}$ residual nuclei, one of which escapes the film
into the VBPC gas, generating a signal. 

In a previous comparison of the time-of-flight (ToF) response from
MG and $^{3}\mathrm{He}$ detectors \cite{MGatCNCS}, MG displayed
an increased shoulder relative to $^{3}\mathrm{He}$ at energy transfers
close to the elastic-scattering peak from vanadium. A shoulder contribution
of this magnitude would compromise T-REX operation. Monte Carlo studies
predict that internal shielding, incorporated in the grids, will reduce
this multiple-scattering shoulder, and reduce the sensitivity of MG
to background neutrons in general. The goal of the present work is
to verify the effect of internal grid shielding.

Technical details are given Sec.~\ref{sec:Technical-Details}, followed
by a description of the EMMA measurements and a presentation of results
in Sec.~\ref{sec:Measurements-at-EMMA}. The results are compared
to Monte Carlo simulations in Sec.~\ref{sec:Monte-Carlo-Simulations}
and Sec.~\ref{sec:Summary-and-Conclusions.} provides a summary and
conclusions.

\section{\protect\label{sec:Technical-Details}Technical Details}

\begin{figure}[h]
\includegraphics[width=1\columnwidth]{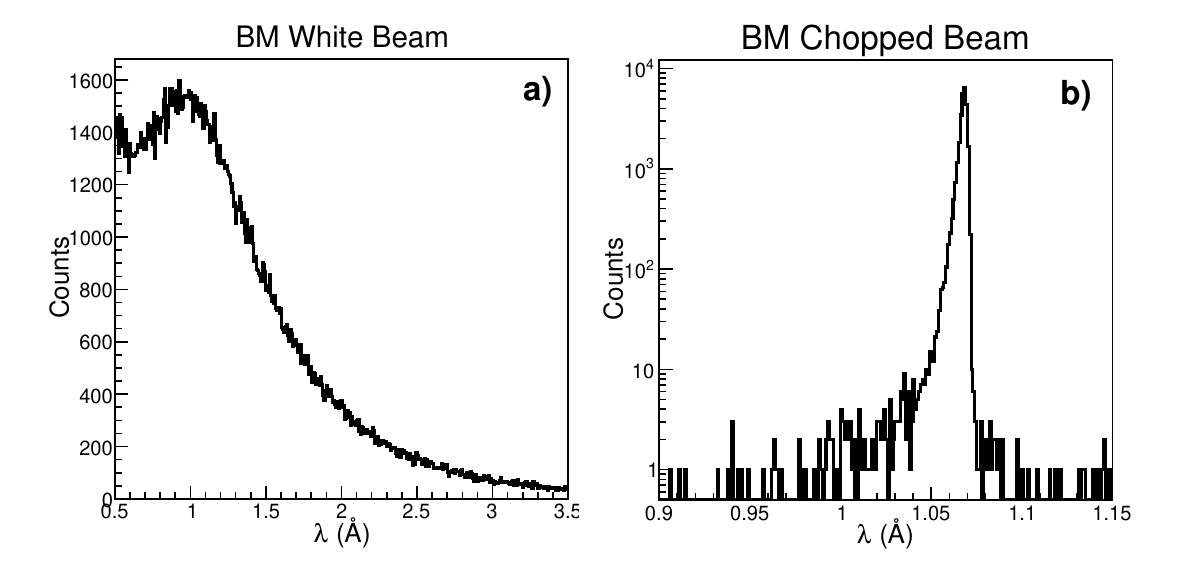}

\caption{\protect\label{fig:Beam-Monitor}Neutron wavelength distributions
at the beam monitor, for white beam (a) and quasi-monochromatic, chopped
beam (b).}
\end{figure}

Two prototypes, TRP1 and TRP3 (Fig.~\ref{fig:TRP1/3-direct-beam})
were tested, each a column of 12 grids, each grid having $6\times20$
voxels of dimensions $23.5\times24.0\times9.5\:\mathrm{mm^{3}}$.
Both detectors employed a nominally identical configuration of 0.5~mm
radio-purity Al (RP-Al) normal blades coated with $\mathrm{^{10}B}$-enriched
(97\%) $\mathrm{B_{4}C}$. RP-Al reduces background due to alpha emission
from actinide impurities in Al \cite{MG-alpha,MGalpha1} by factors
up to several hundred. The nominal coating thickness was $\approx1\:\mu\mathrm{m}$
on the front voxels, rising to $\approx2\:\mu\mathrm{m}$ at the rear.
However TRP-1 employed radial blades of uncoated, 0.5~mm RP-Al, while
TRP3 had 1~mm radial blades of $\mathrm{Al/B_{4}C}$ composite, plated
with a nominal $\mathrm{25\:\mu m}$ of Ni alloy. The $\mathrm{Al/B_{4}C}$,
which is 31\% by weight of natural $\mathrm{B_{4}C}$, provides internal
neutron shielding \cite{MG-materials}, while the Ni plating suppresses
alpha emission from the Al in the composite \cite{MG-alpha}, which
is not of radio purity. The the lower 6 grids of TRP-3 (TRP-3A) were
electro plated, while the upper 6 (TRP-3B) were electroless plated.
The latter technique produces a more uniform thickness of plating,
which is better at suppressing alpha background, but the effect, if
any, on ToF line shape was not known.

An 80\%-Ar, 20\%-$\mathrm{CO_{2}}$ gas mixture operated at STP was
employed in both detectors and signals from wires and grids were read
out by VMM3A-based electronics \cite{MG_VMM,VMM3A}. The detectors
were mounted side-by-side (Fig.~\ref{fig:TRP1/3-direct-beam}) on
an x-y translation table, so that specific locations of the detectors
could be targeted by the direct neutron beam (Sec.~\ref{subsec:Direct-Beam-Measurements}).
For neutron scattering measurements the detectors were placed below
the sample (Sec.~\ref{subsec:Extended-Direct-Beam}).

Measurements took place at the EMMA test beam line of the ISIS spallation
source \cite{EMMA}, which has a 16m flight path from the moderator
to the beam collimator. Neutron flight times up to 20~ms, corresponding
to a maximum wavelength of 4.7~$\textrm{\AA},$ were recorded, but
peak intensity occurred at $\approx1\:\textrm{\AA}$ (81.8 meV). Both
white and quasi-monochromaric ($\approx1.06\:\textrm{\AA})$ neutron
beams were employed, collimated by 4 remotely movable $\mathrm{B_{4}C}$
jaws. or optionally a 2~mm diameter pin hole bored through a $\mathrm{B_{4}C}$
tile.

Accumulated neutron intensity during a run was determined from the
accumulated proton-beam charge on the spallation target and recorded
counts on the Beam Monitor (BM), a $25\times25\times0.25\:\mathrm{mm^{3}}$
sheet of GS1 \cite{BeamMon} Li-glass scintillator. The wavelength
distributions of the white and chopped beam, measured by the BM, are
displayed in Fig.~\ref{fig:Beam-Monitor}. In the following sections
all counting rates in the MG detectors are expressed as normalised
rates, that is divided by the integrated counts in the BM.

\section{\protect\label{sec:Measurements-at-EMMA}Measurements at EMMA}

\subsection{\protect\label{subsec:Direct-Beam-Measurements}Beam Scans with Direct
Beam}

\begin{figure}[h]
\includegraphics[width=0.9\columnwidth]{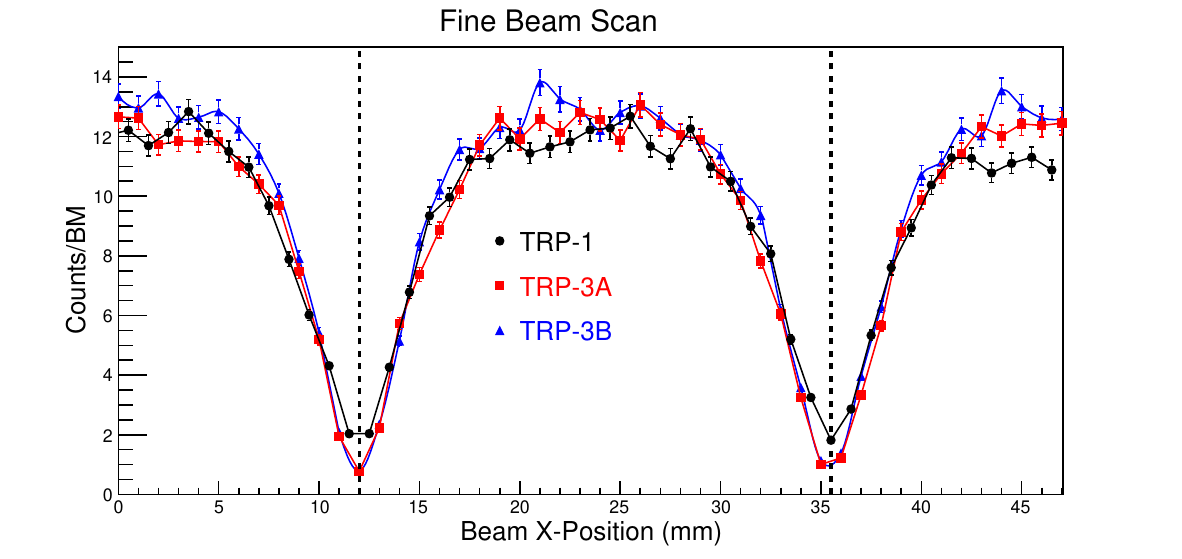}

\caption{\protect\label{fig:Position-scan}Scans with a 2\_mm diameter beam
for TRP-1, TRP-3A and TRP-3B. Normalised counts are the integrals
of the MG wavelength distribution divided by the integrated beam monitor
counts, where only the forward voxels in the $z$ direction have been
selected. The integration limits were $\lambda=0.5-1.5\:\textrm{\protect\AA}.$
The vertical dotted lines show the positions of the voxel boundaries. }
\end{figure}

Fine beam scans were performed to measure the position dependence
of the detection efficiency, as expressed by the normalised rate.
A `white' neutron beam (Fig.~\ref{fig:Beam-Monitor}a) was employed
to maximise intensity and the beam cross section was reduced to 2~mm
diameter using the $\mathrm{B_{4}C}$ pin-hole collimator. MG and
BM counts were integrated over the range $\lambda=0.5-1.5\:\textrm{\AA}$.

Fig.~\ref{fig:Position-scan} shows normalised voxel counts for TRP-1,
TRP-3A and TRP-3B as the beam was scanned along the x direction in
steps of 1~mm. The dips where the beam crossed a voxel's radial-blade
boundary are slightly more pronounced for TRP-3A/B due to their thicker,
neutron-opaque blades. Otherwise the scanned distributions are similar
in shape to those in Ref.~\cite{MG_VMM}. At the voxel centres the
normalised rates are very similar, showing that the signal threshold
levels and $\mathrm{B_{4}C}$ coating thicknesses do not vary greatly
from voxel to voxel.

\begin{figure}[h]
\includegraphics[width=1\columnwidth]{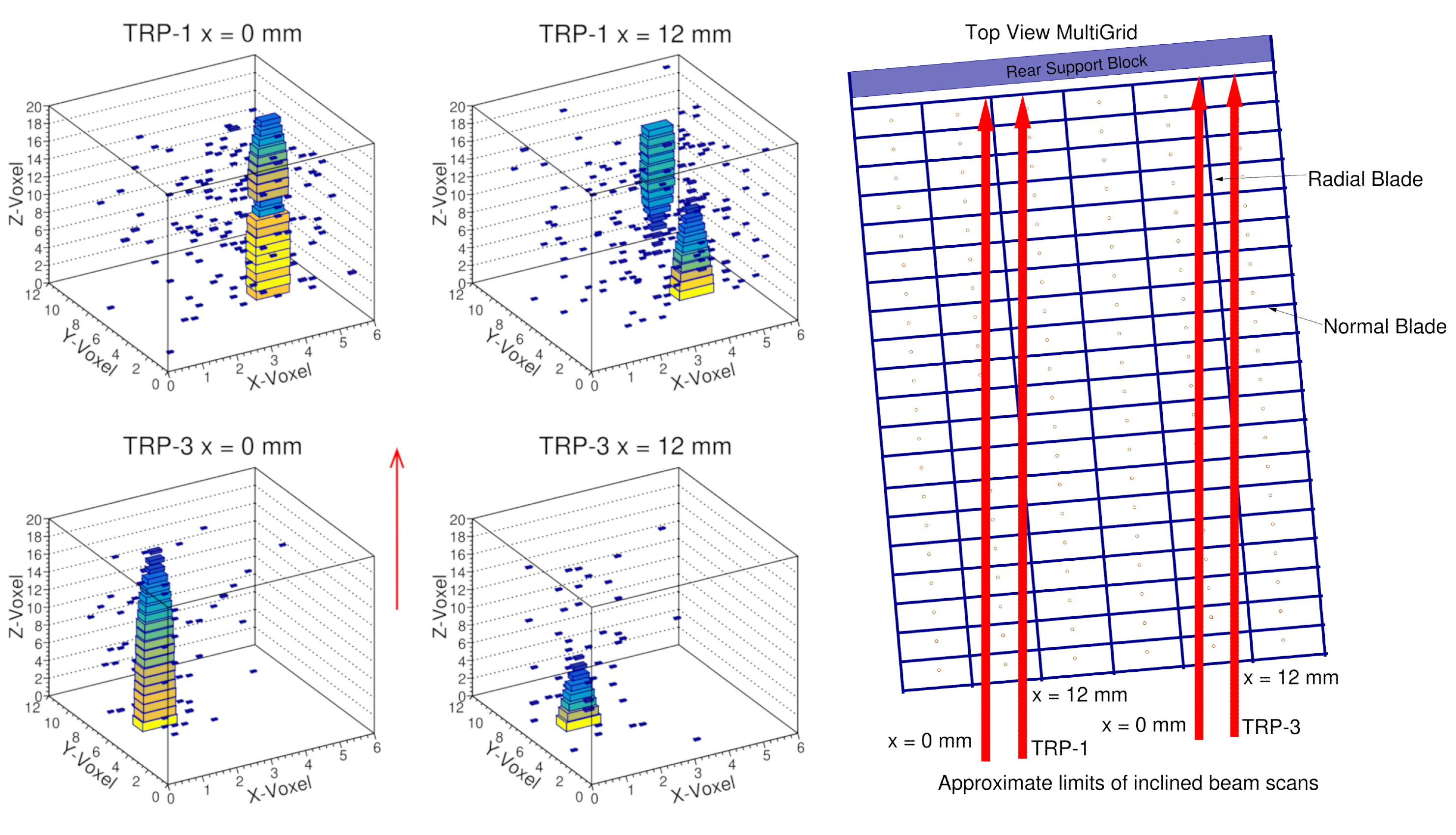}

\caption{\protect\label{fig:Scan3D}Angled beam scans. Right: a schematic of
the orientation of the MG with respect to the incident beam. Left:
a 3D view of active voxels in TRP-1 and TRP-3 at two positions ($x=0,12$~mm)
of the angled beam scan. The red arrow shows the neutron direction.
The colour and size of the `tiles' show the relative number of counts
in a voxel. The scatter of hits outside the main beam result from
beam halo and multiple scattering.}
\end{figure}

Angled beam scans, performed in steps of 2~mm, employed a $3\times3\:\mathrm{mm^{2}}$
quasi-monochromatic beam (Fig.~\ref{fig:Beam-Monitor}b). This tested
the ability of the Al/B4C radial blades to capture (without producing
a signal) mutlply-scattered neutrons, which arrive slightly off perpendicular
incidence. The two prototypes were inclined at an angle of 5$\pm1$
deg. with respect to the incident beam. Fig.~\ref{fig:Scan3D}, left
panel, shows in 3D the columns of voxels, where the beam interacts,
made at the end points of the scans at $x=0$~mm and $x=12$~mm
(Fig.~\ref{fig:Scan3D} right panel). At the $x=12$ points TRP-1
shows beam crossing from the struck column to its next neighbour in
the x-direction, while for TRP-3 there is no crossing. Note that the
reduced counting rate in z-voxels 9, 10 of TRP-1 resulted from an
instrumental issue which reduced the detection efficiency of grids
9 and 10.

\begin{figure}[!h]
\includegraphics[width=1\columnwidth]{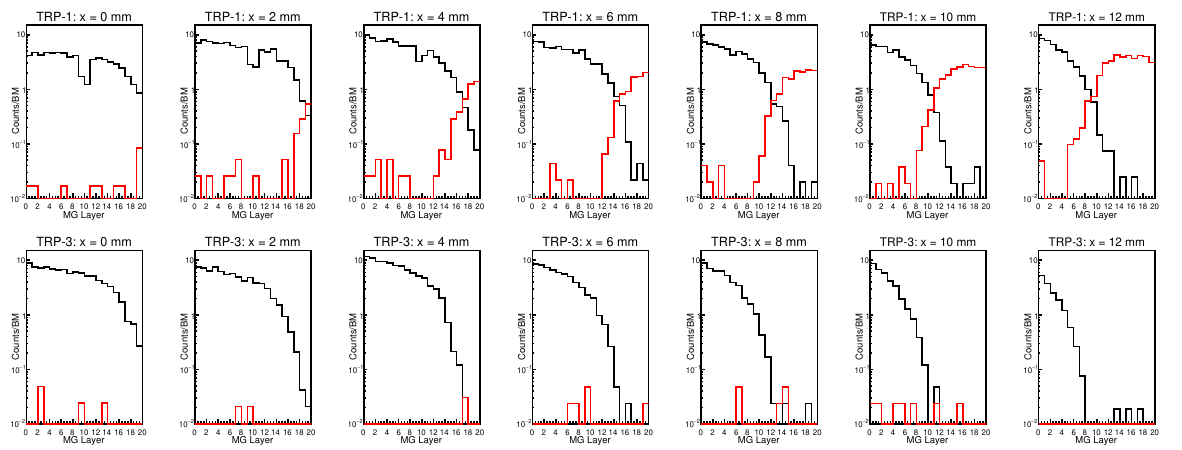}

\caption{\protect\label{fig:Angled-scans}Z-distributions of normalised counts
in illuminated voxels. Top row: TRP-1, bottom row: TRP-3, black: struck
voxel column, red: neighbouring voxel column.}
\end{figure}

Fig,~\ref{fig:Angled-scans} shows in 1D the z-distributions of voxel
counts in the struck voxel column (black) and its next neighbour (red).
TRP-1, with relatively transparent radial blades shows the beam crossing
into the neighbour as the beam is scanned towards the voxel boundary,
while TRP-3 shows no crossing, due to its opaque $\mathrm{Al/B_{4}C}$
radial blades. Thus the detection of neutrons, which enter the detector
at angles off normal incidence to the normal blades, is suppressed.

\subsection{\protect\label{subsec:Extended-Direct-Beam}Extended Direct Beam
Measurements at Normal Incidence}

\begin{figure}[h]
\includegraphics[width=1\columnwidth]{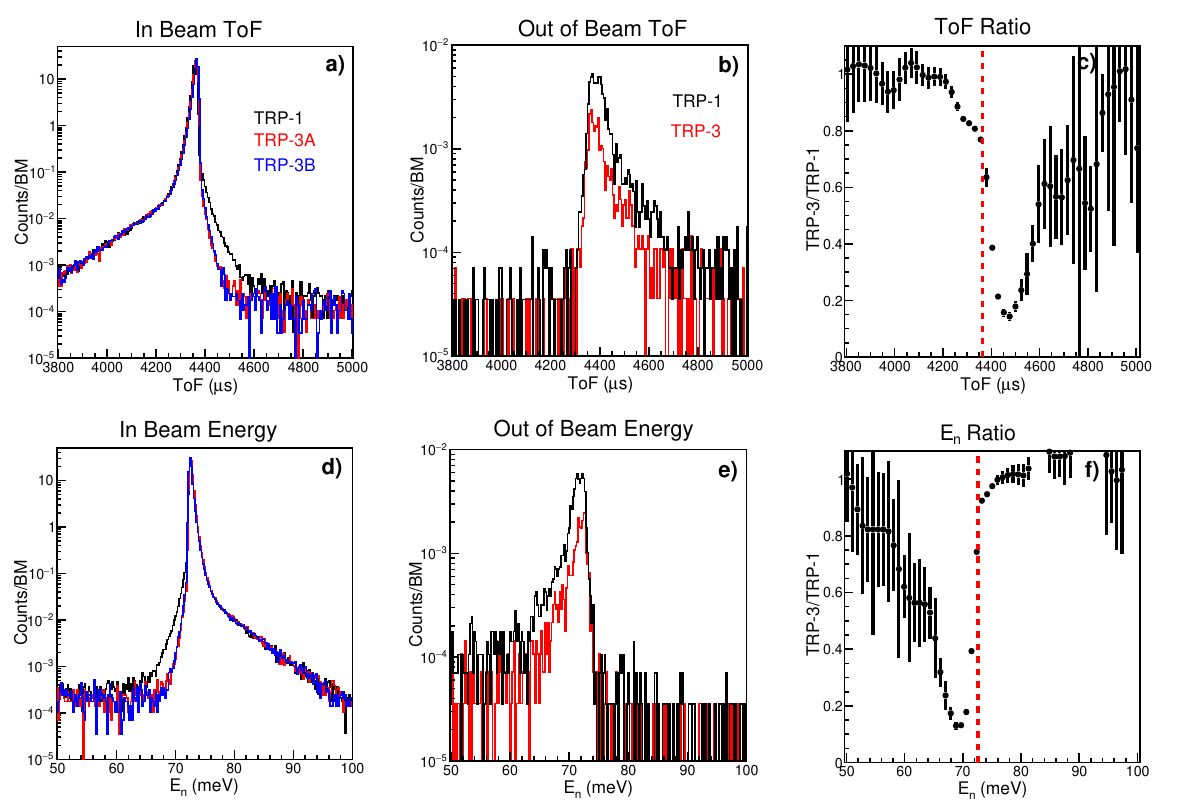}

\caption{\protect\label{fig:TRP1/TRP3-Direct-TOF}a) in-beam ToF distributions,
b) out-of-beam ToF, c) in-beam ratio of TRP-3/TRP-1 ToF dependence,
d) in-beam energy distribution, e) out-of-beam energy distribution,
f) in-beam ratio of TRP-3/TRP-1 energy dependence. The red dotted
lines in panels c,f denote the peak positions for ToF and energy respectively.}
\end{figure}

A $10\times10\:\mathrm{mm^{2}}$ quasi-monochromatic neutron beam
was directed at the centres of front voxels in TRP-1, TRP-3A and TRP-3B,
and ToF recorded. Fig.~\ref{fig:TRP1/TRP3-Direct-TOF}a displays
the in-beam ToF distributions, aligned to compensate for small variations
in flight distances to individual voxels. The TRP-3A and TRP-3B in-beam
distributions are very similar and show significantly less shoulder
than TRP-1 in the ToF range just above the peak at $4364\:\mu\mathrm{s}$.
The counting ratio TRP-3/TRP-1 (Fig.~\ref{fig:TRP1/TRP3-Direct-TOF}c)
shows that maximum shoulder reduction occurs around 4460 us, where
the ratio falls to 0.14. 

Fig.~\ref{fig:TRP1/TRP3-Direct-TOF}b shows ToF when the prototype
was not in the beam, where the counting rate came from scattering
and beam halo. There were insufficient counts to separate TRP-3A and
TRP-3B, but it is clear that TRP-3 is much less sensitive to background
than TRP-1.

Fig.~\ref{fig:TRP1/TRP3-Direct-TOF}d,e,f show equivalent distributions
where ToF has been converted to neutron energy. Neutron energy peaks
at 72.5~meV and the TRP-3/TRP-1 ratio minimises at around 70~meV.

Based on an estimated BM efficiency of $0.60\pm0.03$\% at 1.06~$\textrm{\AA}$
the overall MG detection efficiencies are TRP-1: 48.7\%, TRP-3A:51.0\%,
TRP-3B:51.9\%.

\subsection{\protect\label{subsec:Scattered-Neutron-Measurements}Neutron Scattering
from Vanadium}

\begin{figure}[h]
\includegraphics[width=1\columnwidth]{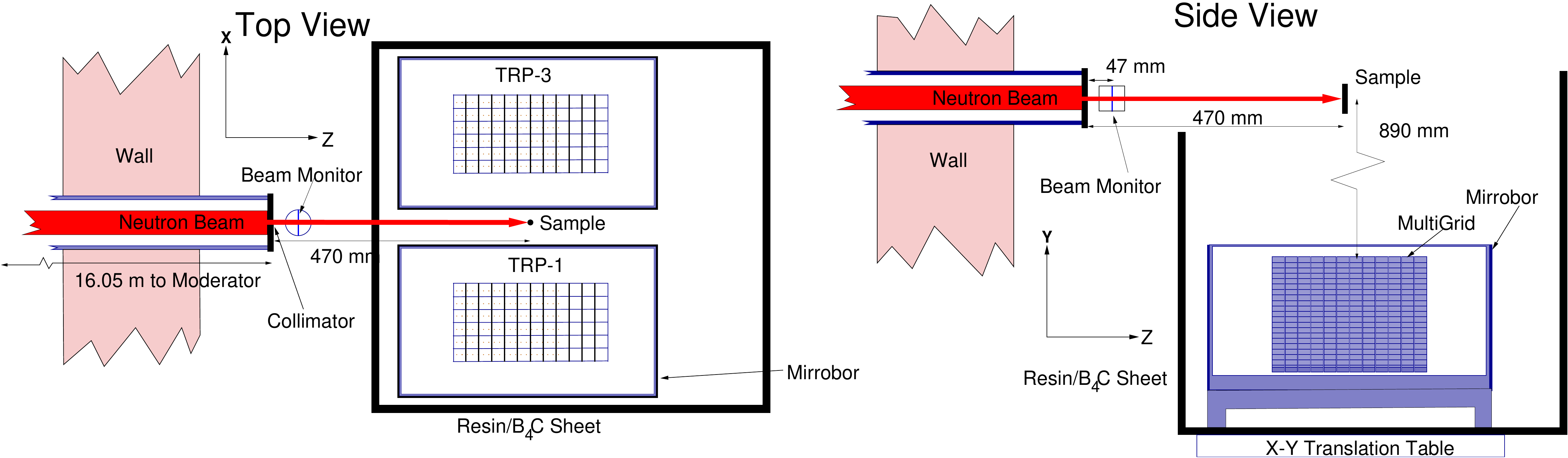}

\caption{\protect\label{fig:V-scat}Schematic of the vanadium .scattering setup
at EMMA, showing the positioning of TRP-1 and TRP-3 with respect to
the sample, beam monitor and beam collimator.}
\end{figure}

A vanadium scattering sample was installed 470~mm from the collimator
and the detectors were positioned on their backs below the sample
(Fig.~\ref{fig:V-scat}). This provided the maximum achievable flight
path of around 1~m. The sample, a solid rod of vanadium 8 mm in diameter,
was illuminated by a $10\times20\:\mathrm{mm^{2}}$ chopped beam.
Initial runs were made with unshielded detectors, apart from 5~mm
Mirrobor sheet \cite{mirrobor} glued to the side panels. Subsequently
a shielding enclosure composed of resin/$\mathrm{B_{4}C}$ sheets
was build around the detectors, extending approximately up to beam
height.

\begin{figure}[h]
\includegraphics[width=1\columnwidth]{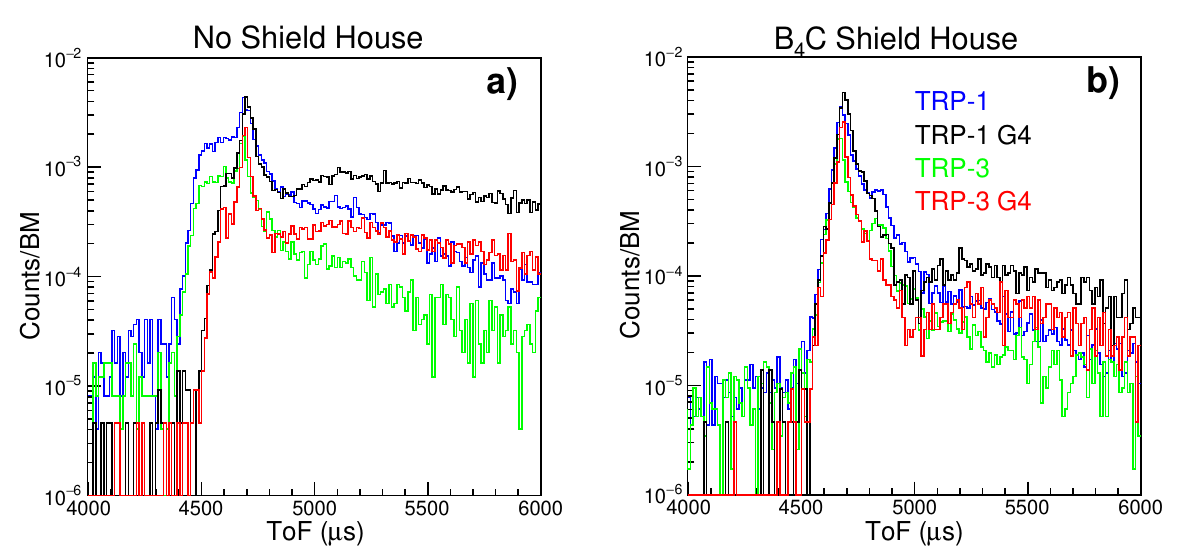}

\caption{\protect\label{fig:V-scat-shielding}Comparison of scattered-neutron
ToF distributions with no shielding (a) and with shielding installed
(b) for detectors TRP-1 and TRP-3. Sample-out background has not been
subtracted. Also shown are equivalent calculations from the Geant-4
model of the experiment, described in Sec.~\ref{subsec:Scattering-Measurements}.}
\end{figure}

Without shielding the ToF distributions show a peak from V scattering
(Fig.~\ref{fig:V-scat-shielding}a), superimposed on a large background
continuum. The amount of background registered by TRP-3 is significantly
lower than TRP-1. Insufficient time was available to run sample out
during the unshielded test, but after resin/$\mathrm{B_{4}C}$ sheets
were installed sample-in and sample-out were run for approximately
equal times. Fig.~\ref{fig:V-scat-shielding}b shows the ToF distributions
after the shielding house was installed, which reduced background
on each side of the ToF peak. However TRP-3 still registered less
background at longer flight times.

\begin{figure}[h]
\includegraphics[width=1\columnwidth]{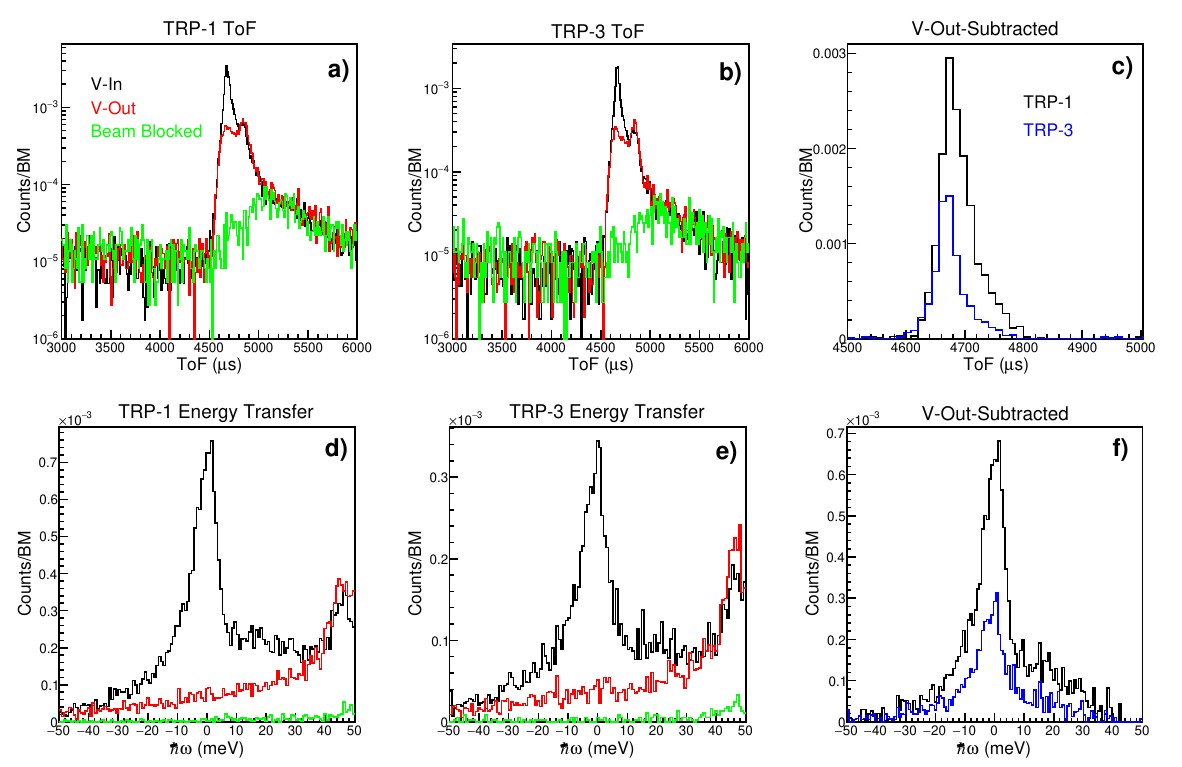}

\caption{\protect\label{fig:V-scattering}Scattering from the V sample with
the shielding enclosure installed. Top row ToF, bottom row energy
transfer.}
\end{figure}

Fig.~\ref{fig:V-scattering} shows ToF and energy-transfer measurements
made with shielding installed. Panels a,b show sample-in and sample-out
ToF distributions, as well as measurements made with the beam blocked
by a $\mathrm{B_{4}C}$ tile placed over the collimator. The latter
shows the dominant effect, outside the peak region, on background
due to neutrons which penetrate the relatively weak shielding around
the collimator assembly. Panel c shows relatively clean ToF distributions
after sample-out subtraction. 

Panels d,e,f show the same data after conversion to the transferred
energy $\hbar\omega$ in the scattering process. ToF to the sample
and incident neutron energy were inferred from ToF at the BM, while
the final neutron energy was obtained after subtraction of time at
the sample from time at the MG. Note that the detectors did not `point'
at the sample, so that scattered neutrons did not hit the MG perpendicular
to the front face. Thus the opaque radial blades of TRP-3 cut away
more non-normal neutrons than TRP-1, which had transparent radial
blades. TRP-3 normalised counts, integrated over the elastic-peak
region ($4600-4800\:\mu s$), are $45\pm1\%$ of TRP-1, mainly due
to its reduced sensitivity to non-normal neutrons.

\section{\protect\label{sec:Monte-Carlo-Simulations}Comparison of EMMA Measurements
with Geant-4 Simulations}

A model of neutron interactions in MG detectors \cite{MG_G4} has
been developed using the Geant4 \cite{G4_0} toolkit and was extended
to replicate the test at EMMA. In the model, neutron capture on $\mathrm{^{10}B}$
produces $\mathrm{^{4}He}$ or $\mathrm{^{7}Li}$ ions in the $\mathrm{B_{4}C}$
film coating a normal blade. Those ions which escape the film are
detected in the Ar/$\mathrm{CO_{2}}$ gas. Accurate modelling of multiple
scattering effects in air and the bulk objects in and around the detectors
is a major goal of these calculations. 

The Geant-4 physics list included high precision neutron and charged-particle
interaction classes (G4HadronPhysicsQGSP\_BIC\_AllHP), augmented by
thermal neutron scattering (G4NeutronHPThermalScattering) and thermal
cross section data bases (G4NeutronHPThermalScattering) below 4~eV
in energy. Gamma interactions and ion energy loss when tracking through
materials used an enhanced low-energy electromagnetic package G4EmLowEPPhysics.
Where possible, the NCrystal \cite{ncrystal} description of materials
replaced standard Geant-4, so that effects such as Bragg scattering
in Al are modelled accurately \cite{NC1}. Where the molecular structure
of an employed material has been encoded as input to NCrystal, that
material was modelled using NCrystal.

As with the data, the simulations of MG counting rates have been normalised
by division by the integrated counts in the BM. A pulse height threshold
of 2 MeV has been applied to the simulated BM pulse-height spectrum
to remove gamma-ray interactions, giving a detection efficiency 0.67\%
at $1.06\:\textrm{\AA}.$ This is higher than the \textcolor{black}{established
}value of 0.60\%. However the simulation did not consider quenching
of the scintillation intensity from post-capture $\mathrm{^{4}He}$
and $\mathrm{^{3}H}$ ions \cite{birks} or transport of scintillation
photons from the thin sheet of glass, which reduce and smear the neutron
capture signal. In the following, the simulated counting rates from
the BM have been scaled by a factor $f=0.6/0.67.$

\subsection{\protect\label{subsec:Direct-Beam}Direct Beam Comparisons}

For direct-beam comparisons the geometry of the Geant-4 model was
configured as in Fig.~\ref{fig:TRP1/3-direct-beam} and calculations
made for the angled-incidence scans (Sec.~\ref{subsec:Direct-Beam-Measurements})
and the normal-incidence runs at voxel centre (Sec.~\ref{subsec:Extended-Direct-Beam}). 

\begin{figure}[h]
\begin{center}\includegraphics[width=0.8\columnwidth]{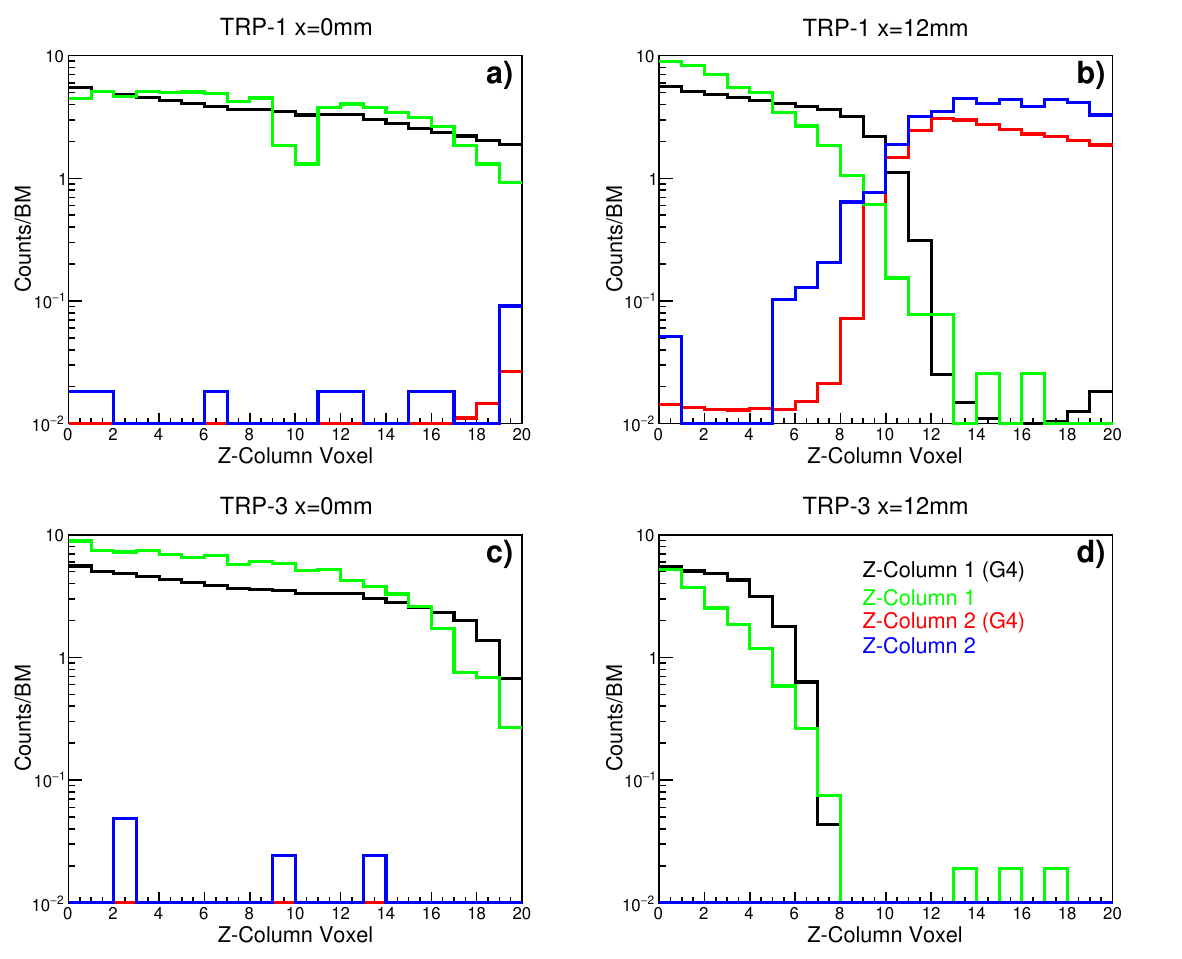}\end{center}

\caption{\protect\label{fig:Angled-comp}Angled scan, comparison with the Geant-4
model. Top row: TRP-1 z-distributions of the normalised voxel counts
along the struck (column 1) and neighbouring (column 2) voxel columns
at the lower (a) and upper (b) x positions of the angled scan. Bottom
row: as top row for TRP-3, lower (c) and upper (d) x positions.}

\end{figure}

Fig.~\ref{fig:Angled-comp} compares the angled-scan measurements
displayed in Fig.~\ref{fig:Angled-scans} with the simulation. The
data are from extended measurements at the $x=0$~mm and $x=12$~mm
limits of the scan. For TRP-1 neutrons pass relatively unhindered
through the Al radial blade, from the struck column of voxels to its
neighbour, in agreement with the simulation. However for TRP-3 the
absence of any cross over of neutrons from the struck column to its
neighbour is also reproduced well by the simulation and confirms the
opacity of the $\mathrm{Al/B_{4}C}$ radial blades. Compared to the
data the model predicts more abrupt drops in counting rate close to
voxel boundaries. This may be due to the uncertainty in the detector
angle ($5\pm1$deg.) and the halo on the collimated beam.

\begin{figure}[h]
\includegraphics[width=1\columnwidth]{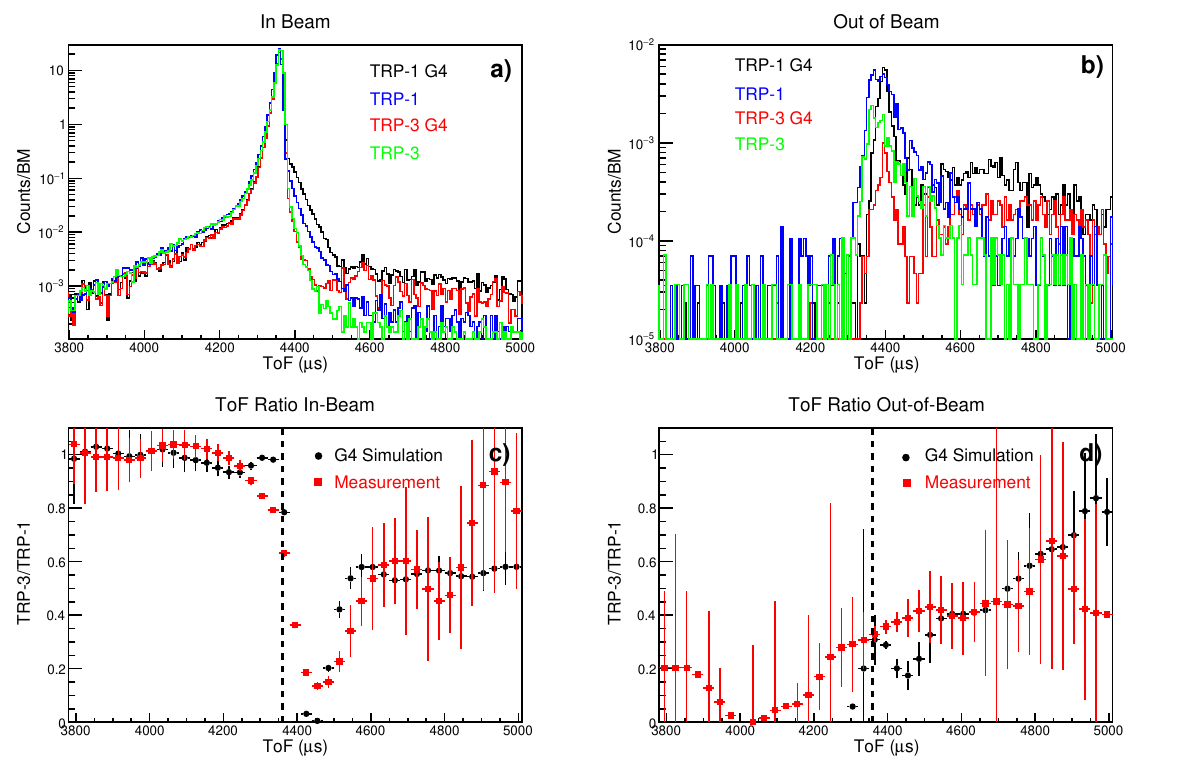}

\caption{\protect\label{fig:Normal-incidence-direct}Comparison of data with
the Geant-4 simulation for direct beam incident on the centre of a
voxel column, . a) ToF from the in-beam detector. b) Tof from the
out-of-beam detector. c) Ratio of TRP-3/TRP-1 for the in-beam ToF.
d) Ratio of TRP-3/TRP-1 for the out-of-beam ToF. The dotted lines
show the ToF peak position from in-beam data. For display purposes
the ratio spectra have been smoothed \cite{smooth} to damp fluctuations
in low counting bins.}
\end{figure}

Fig.~\ref{fig:Normal-incidence-direct}a compares data with the simulation
of ToF spectra, obtained with a $10\times10\:\mathrm{mm^{2}}$ beam
incident on the centre of selected voxel columns in TRP-1 and TRP-3.
The simulated normalised counts are quite close to the data at ToF
values below the peak as the event generator sampled ToF from the
measurement at the BM (Fig.~\ref{fig:Beam-Monitor}b) and the tail
at low flight times arises mainly from the tail on the incident spectrum.
Above the peak the simulation over estimates the measured background,
but the measured ratio of TRP-3/TRP-1 (Fig.~\ref{fig:Normal-incidence-direct}c)
counts is reproduced well. 

For the out-of-beam detector (Fig.~\ref{fig:Normal-incidence-direct}b)
the small residual counting rate results from neutron scattering off
the in-beam detector, other materials in-beam and a significant halo
around the main beam. Both simulation and data predict considerably
lower rates in TRP-3 (Fig.~\ref{fig:Normal-incidence-direct}d) compared
to TRP-1.

Normalised counts for data and simulation, integrated over the ToF
peak range $4250-4600\:\mu s$, are given in Table~\ref{tab:Integrated-counts}.
With TRP-1, two inefficient grids have depressed the in-beam rate
slightly. For TRP-3 the simulated slight drop in in-beam counts compared
to TRP-1 is due to the thicker, opaque radial blades.

Given that the background was significant and difficult to model,
the simulation comes quite close to the out-of-beam totals and TRP-3/TRP-1
ratio. Both data and simulation show a large reduction in the background
detection rate of TRP-3.

\begin{table}[h]
\begin{center}%
\begin{tabular}{|c|c|c|c|c|}
\hline 
{\small Detector} & \begin{cellvarwidth}[t]
\centering
{\small Counts/BM}{\small\par}

{\small In-Beam}
\end{cellvarwidth} & \begin{cellvarwidth}[t]
\centering
{\small TRP-3/TRP-1}{\small\par}

{\small In-Beam}
\end{cellvarwidth} & \begin{cellvarwidth}[t]
\centering
{\small Counts/BM $(\times10^{-2})$}{\small\par}

{\small Out-of-Beam}
\end{cellvarwidth} & \begin{cellvarwidth}[t]
\centering
{\small TRP-3/TRP-1}{\small\par}

{\small Out-of-Beam}
\end{cellvarwidth}\tabularnewline
\hline 
\hline 
{\small TRP-1} & {\small$80.58\pm0.05$} & -- & {\small$7.55\pm0.16$} & --\tabularnewline
\hline 
{\small TRP-3} & {\small$84.42\pm0.05$} & {\small$1.048\pm$0.001} & {\small$2.81\pm0.10$} & {\small$0.373\pm0.016$}\tabularnewline
\hline 
{\small TRP-1 G4} & {\small$71.03\pm0.04$} & -- & {\small$4.34\pm0.10$} & --\tabularnewline
\hline 
{\small TRP-3 G4} & {\small$68.81\pm0.04$} & {\small$0.969\pm0.001$} & {\small$0.89\pm0.05$} & {\small$0.204\pm0.011$}\tabularnewline
\hline 
\end{tabular}\end{center}

\caption{\protect\label{tab:Integrated-counts}Direct beam incident on voxel
centres: integrated counts for TRP-1 and TRP-3, in-beam and out-of-beam.
The integrals span the ToF range $4250-4600\:\mu s$. Uncertainties
are statistical.}
\end{table}

\subsection{\protect\label{subsec:Scattering-Measurements}Vanadium Scattering
Comparisons}

\begin{figure}[h]
\includegraphics[width=1\columnwidth]{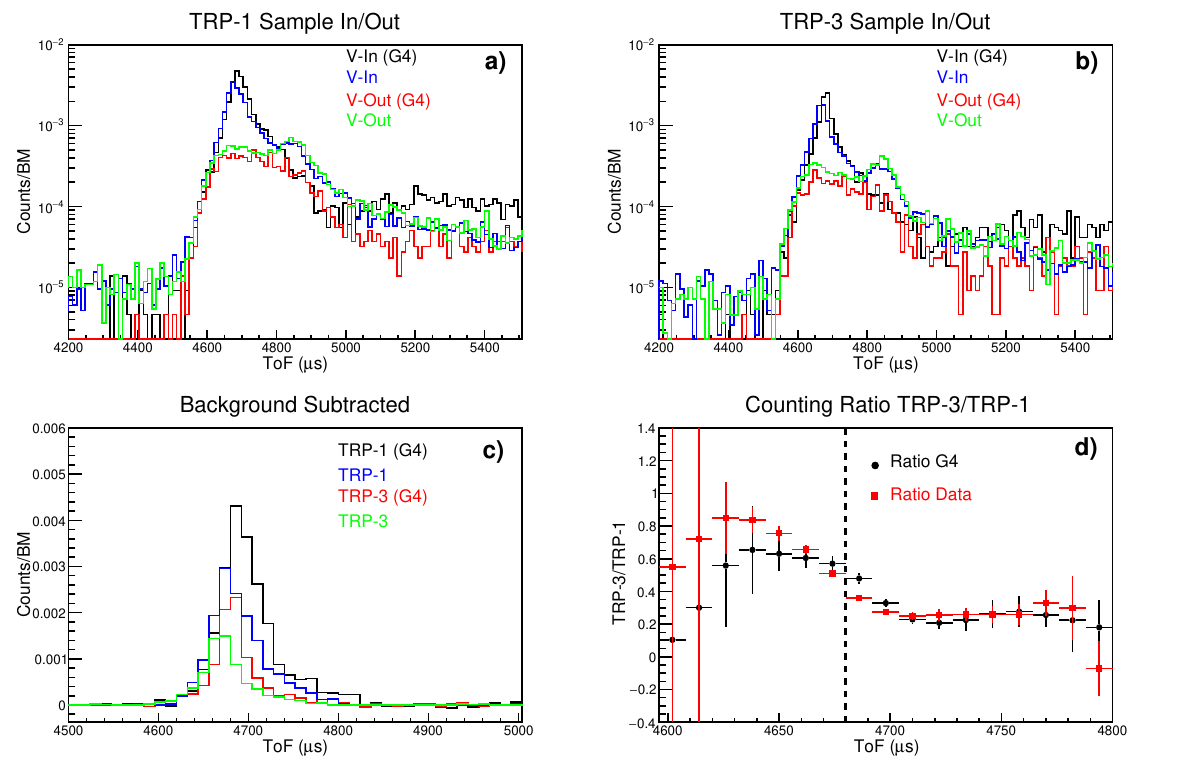}

\caption{\protect\label{fig:Vscat1}Comparison of measured with simulated ToF
spectra for scattering from the V cylinder, with the resin/B4C shielding
house installed: a) TRP-1 sample in and out, b) TRP-3 sample in and
out, c) sample-out subtracted for TRP-1 and TRP-3, d) TRP-3/TRP-1
ratio for the subtracted spectra. The dashed line in d) shows the
position of the ToF peak. Error bars denote statistical uncertainties.}
\end{figure}

\begin{table}[h]
\begin{center}%
\begin{tabular}{|c|c|c|c|c|}
\hline 
{\small Detector} & \begin{cellvarwidth}[t]
\centering
{\small Counts/BM $(\times10^{-2})$}{\small\par}

{\small V In}
\end{cellvarwidth} & \begin{cellvarwidth}[t]
\centering
{\small Counts/BM $(\times10^{-2})$}{\small\par}

{\small V Out}
\end{cellvarwidth} & \begin{cellvarwidth}[t]
\centering
{\small Counts/BM $(\times10^{-2})$}{\small\par}

{\small Subtracted}
\end{cellvarwidth} & \begin{cellvarwidth}[t]
\centering
{\small TRP-3/TRP-1}{\small\par}

{\small Subtracted}
\end{cellvarwidth}\tabularnewline
\hline 
\hline 
{\small TRP-1} & {\small$2.357\pm$0.014} & {\small$0.843\pm0.009$} & {\small$1.514\pm0.017$} & {\small --}\tabularnewline
\hline 
{\small TRP-3} & {\small$1.131\pm0.010$} & {\small$0.462\pm0.006$} & {\small$0.669\pm0.012$} & {\small$0.449\pm0.009$}\tabularnewline
\hline 
{\small TRP-1 G4} & {\small$2.828\pm0.036$} & {\small$0.666\pm0.018$} & {\small$2.162\pm0.040$} & {\small --}\tabularnewline
\hline 
{\small TRP-3 G4} & {\small$1.223\pm0.024$} & {\small$\mathrm{0.324\pm0.012}$} & {\small$0.900\pm0.027$} & {\small$0.416\pm0.015$}\tabularnewline
\hline 
\end{tabular}\end{center}

\caption{\protect\label{tab:Integrated-counts-1}Vanadium scattering: comparison
of simulated and measured normalised counts for TRP-1 and TRP-3. Normalised
counts have been integrated are over the ToF range $4600-4800\:\mathrm{\mu s}$.
Uncertainties are statistical.}
\end{table}

For the neutron scattering simulation the Geant-4 model followed the
geometry displayed in Fig.~\ref{fig:V-scat}, with the detectors
placed below the solid vanadium sample. Calculations were made with
and without the resin-$\mathrm{B_{4}C}$ shielding enclosure which
was placed around the detectors.

Fig.~\ref{fig:V-scat-shielding}a compares simulated and measured
ToF spectra from TRP-1 and TRP-3, without the shielding enclosure.
No sample-out background has been subtracted. The sources of the large
background at EMMA are difficult to model accurately and there are
obvious differences in data and simulation outside of the peak region
at $\mathrm{ToF}\sim4680\:\mathrm{\mu s}.$ However data and simulation
agree that TRP-3 sees significantly less background than TRP-1.

With the shielding enclosure installed (Fig.~\ref{fig:V-scat-shielding}b),
the background is reduced overall, but both data and simulation show
that TRP-3 continues to see less background at longer flight times.
Fig.~\ref{fig:Vscat1} gives a more detailed comparison of the shielded
runs, including sample-out spectra and sample-out-subtracted spectra.
After subtraction (Fig.~\ref{fig:Vscat1}c), reasonably clean ToF
peaks emerge.

The ToF dependence of the ratio of TRP-3/TRP-1, after sample-out subtraction,
is shown in Fig.\ref{fig:Vscat1}d and again the agreement between
the model and simulation is very good. As ToF increases through the
peak region at around 4680~$\mathrm{\mu s}$, the ratio drops from
$\approx0.8$ to $\approx0.3.$ The opaque radial blades of TRP-3
are suppressing the neutrons which, through multiple scattering, are
following a less direct path to the detector.

Table~\ref{tab:Integrated-counts-1} gives the counts in the peak
regions, integrated over the ToF range $4600-4800\:\mathrm{\mu s}$.
In terms of absolute normalised counts, the agreement between the
model and data is reasonable. However agreement on the counting ratio
TRP-3/TRP-1 in the ToF peak region is excellent. Systematic uncertainties
in absolute comparisons arise from the measured and calculated BM
efficiency, discussed previously, and also the calculated probability
of post-capture ions producing a signal above threshold.

Separately, the collection of charge produced by the $\mathrm{^{4}He}$
and $\mathrm{^{7}Li}$ ions in the MultiGrid gas has been calculated
using a Garfield++ \cite{garfieldpp} based model. Ref.\cite{MG_VMM}
gives some detail of this model of a single MG voxel, which calculates
the loss of signal due to inefficient charge collection. The present
calculations (Table~\ref{tab:Integrated-counts},\ref{tab:Integrated-counts-1})
do not include any `Garfield Correction Factor' (GCF) , but do demand
that the ion energy loss in voxel gas (calculated by Geant-4) exceeds
0.1 MeV. This removes gamma-ray background. The GCF also contains
the 0.1 MeV threshold, so that direct factoring into the Geant-4 result
would double count the threshold effect. Application of the 0.1 MeV
threshold to the Geant-4 output reduced the voxel counts by a factor
0.82, while the position-dependent GCF has mean value of 0.64. Ideally
Geant-4 would track ions until they escape the $\mathrm{B_{4}C}$
film and Garfield++ would take over tracking of charge transport in
the VBPC gas \cite{G4-Gf}. However Garfield++ tracking would slow
the overall calculation by a factor $\sim10^{3}$ and procedures to
employ pre-calculated Garfield++ results to modify the basic Geant-4
energy loss are under development. From the present analysis we estimate
that this will reduce the simulated MG counting rate by $\sim15-20\%$.

\section{\protect\label{sec:Summary-and-Conclusions.}Summary and Conclusions.}

MG prototypes, TRP-1 and TRP-3, for the T-REX neutron spectrometer
at ESS, have been compared at the EMMA test beam line of the ISIS
neutron spallation source. The prototypes differ in that TRP-1 has
neutron-transparent Al radial blades, while TRP-3 has opaque radial
blades of $\mathrm{Al/B_{4}C}$ composite. Runs were also made to
probe separately the upper and lower halves of TRP-3, respectively
TRP-3A, TRP-3B, which used different Ni plating techniques on the
radial blades.

The position dependence of detection efficiency was measured using
a 2~mm diameter beam, scanned horizontally across three MG voxels.
Both prototypes show very similar efficiency distributions, apart
from increased dip at the voxel boundaries caused by the thicker,
opaque radial blades of TRP-3. Separate scans of TRP-3A and TRP-3B,
displayed no significant differences in performance. 

Angled scanning was also performed with the detectors set at 5 deg.
with respect to an incident $3\times3\:\mathrm{mm^{2}}$ beam. In
TRP-1 the beam passed through the Al radial blade relatively unhindered,
from the struck column of voxels to the neighbouring column. However
in TRP-3 no trace of beam reached the neighbouring voxel, confirming
the confining nature of the $\mathrm{Al/B_{4}C}$ radial blades. 

Longer normal-incidence runs used a $10\times10\:\mathrm{mm^{2}}$
monochromatic beam at $1.06\:\textrm{\AA}$, centred on a column of
voxels, to compare the ToF line shape from the two prototypes. TRP-3
shows up to a factor 8 less shoulder than TRP-1 in the ToF region
just above the peak, due to the influence of the opaque radial blades.
However the overall detection efficiency of TRP-3 was slightly higher
than TRP-1 due to low-amplitude signals from two grids in the latter.
Background in the out-of-beam detector also displayed a peaked structure
and TRP-3 registered a factor 3 fewer counts than TRP-1, again due
to the opaque radial blades.

Neutron scattering from a 8~mm diameter vanadium sample, placed 470~mm
downstream of the collimator, was measured with the prototypes placed
side-by-side, $\sim1\:\mathrm{m}$ below the sample. The initial run
showed considerable background superimposed on the ToF peak, but TRP-3
saw less background than TRP-1. A shielding enclosure of resin-B4C
sheets, constructed around the detectors, reduced the background considerably
and TRP-3 continued to see less background than TRP-1. After subtraction
of sample-out runs to record the background, reasonably clean ToF
distributions were obtained. Since the detectors did not point directly
at the sample, the integrated peak counting rate from TRP-3 was around
45\% of TRP-1 as the opaque radial blades cut out more of the neutrons
arriving at non-normal incidence. Comparing the ToF dependence, TRP-3
counts were $\sim80$\% of TRP-1 at the short-flight-time side of
the peak, falling to $\sim30$\% at the long-flight-time side.

A computer simulation of the EMMA setup has been made to validate
the Geant-4 description of thermal neutron detection in MG detectors.
The BM was also simulated and comparison to data was made using the
counting-rate ratio of MG/BM. In general the model reproduces the
differences in TRP-1 and TRP-3 well for direct-beam measurements.
Modelling the neutron-scattering setup was more challenging as the
EMMA beam has substantial halo and the end station is very confined,
with structural concrete in close proximity to the detectors. The
simulation over predicted the level of background, but after sample-out
background subtraction, it gives a good account of the difference
in vanadium-scattering response for TRP-1 and TRP-3.

The tests show that the separately examined MG voxels exhibit very
similar efficiencies. The opaque radial blades of TRP-3 are highly
effective at suppression of neutrons which arrive at non-normal incidence
to the detector face. These neutrons are not suppressed by TRP-1.
In the final T-REX spectrometer the MG columns sit at 3~m flight
path and are angled to point directly at the sample. Thus the internal
shielding will have minimal impact on neutrons which arrive directly
from the scattering sample, while neutrons which scatter between the
sample and point of detection, changing their flight paths, will be
suppressed. Suppression of multiple scattering leads to a cleaner
ToF line shape. A strong reduction of shoulders on the ToF distributions
is observed in both direct beam and vanadium-scattering measurements,
as well as reduced sensitivity to background in general. Reduction
of the processes which distort the line shape renders the detector
more sensitive to relatively weak inelastic scattering processes over
a range of energy transfers. 

In general the Geant-4 simulation predicts the effects of internal
MG shielding well, and the present comparisons have driven development
of the MG model. T-REX employs identical grids to the TRP-3B prototype
and current developments have been fed back to the full T-REX simulation.

The series of measurements at EMMA have demonstrated that MG should
match or surpass $\mathrm{^{3}He}$ tubes in terms clean line shape
and background suppression. A comparison of TRP-3 with an array of
10 short $\mathrm{^{3}He}$ tubes has also been made at EMMA and will
be presented in a future publication.

\section*{Acknowledgements}

We wish to thank the following for their invaluable assistance:
\begin{itemize}
\item the ISIS staff for the efficient provision of the neutron beam at
the EMMA facility, 
\item the technicians of the ESS Detector Group and the University of Glasgow,
engaged in the design and construction of Multi-Grid structures and
electronics.
\end{itemize}
\textcolor{black}{The University of Glasgow acknowledge that this
work has been generated in collaboration with and through financial
support by European Spallation Source ERIC under Contract 325103.
Glasgow also acknowledge support from the UK Science and Technology
Facilities Council, Grant ST/V00106X/1.}

\end{document}